\documentclass[twocolumn]{aastex631}

\usepackage{enumitem}
\usepackage{booktabs}
\usepackage{graphicx}
\usepackage{amsmath}
\usepackage[nolist]{acronym}
\usepackage[nameinlink,capitalise,noabbrev]{cleveref}
\crefname{deluxetable}{Table}{Tables}

\newcommand{\pc}{{\,\rm pc}}
\newcommand{\kpc}{{\,\rm kpc}}
\newcommand{\Gyr}{{\,\rm Gyr}}
\newcommand{\Myr}{{\,\rm Myr}}
\newcommand{\kms}{{\,\rm km \, s^{-1}}}
\newcommand{\Msun}{{\,\rm M_\odot}}

\defcitealias{Baek26}{Paper~I}

\begin{document}

\begin{acronym}
    \acro{LOS}{line-of-sight}
    \acro{PA}{position angle}
    \acro{ISM}{interstellar medium}
    \acro{PSF}{point spread function}
    \acro{FWHM}{full width at half maximum}
    \acro{DIG}{diffuse ionized gas}
\end{acronym}

\title{Barflow: Modeling Observed Gas Kinematics and Radial Mass Transport in Barred Galaxies}

\author[0009-0002-0251-9570]{Seungwon Baek}
\affiliation{Department of Physics \& Astronomy, Seoul National University, Seoul 08826, Republic of Korea}

\author[0000-0003-4625-229X]{Woong-Tae Kim}
\affiliation{Department of Physics \& Astronomy, Seoul National University, Seoul 08826, Republic of Korea}
\affiliation{SNU Astronomy Research Center, Seoul National University, Seoul 08826, Republic of Korea}
\email{unitree@snu.ac.kr}

\author[0000-0002-5857-5136]{Taehyun Kim}
\affiliation{Department of Astronomy, Yonsei University, 50 Yonsei-ro, Seodaemun-gu, Seoul 03722, Republic of Korea}

\author[0000-0002-7202-4373]{Dajeong Jang}
\affiliation{Korea Astronomy and Space Science Institute (KASI), 776 Daedeokdae-ro, Yuseong-gu, Daejeon 34055, Republic of Korea}

\author[0000-0003-0957-6201]{SungWon Kwak}
\affiliation{Leibniz-Instit\"ut f\"ur Astrophysik Potsdam (AIP), An der Sternwarte 16, 14482, Potsdam, Germany}


\begin{abstract}
We present the first observational application of the \textit{barflow} model---a flexible kinematic framework for describing nonsinusoidal, shock-associated gas flows in barred galaxies---to PHANGS--MUSE $\mathrm{H}\alpha$ velocity fields of four galaxies: NGC 1512, NGC 3627, NGC 4303, and NGC 4535. The model reproduces the observed gas velocity fields, including the characteristic S-shaped isovelocity contours associated with bars. The inferred gas flows exhibit nonsinusoidal azimuthal velocity profiles, with noncircular motions, defined as departures from the modeled mean rotation velocity, reaching amplitudes comparable to the mean rotation velocity itself.
The normalized amplitudes of noncircular gas motions tend to increase with bar strength, broadly following the simulation-derived relation, which predicts larger amplitudes for gas than for stars at comparable bar
strengths. Compared with the conventional bisymmetric model, the \textit{barflow} model yields mean rotation velocities in closer agreement with circular velocities inferred from gravitational potentials. Combining the modeled radial velocity fields with PHANGS--ALMA CO(2--1) integrated-intensity maps, we estimate the instantaneous net radial mass flux of molecular gas. Net inflow dominates within the bars, with radially averaged rates of $\sim 0.2$--$3.3\Msun\,{\rm yr}^{-1}$ across the sample; these represent estimates at the observed epoch inferred using our kinematic model, rather than time-averaged inflow rates. Our results highlight the importance of accounting for nonsinusoidal gas motions when interpreting the kinematics and mass transport in barred galaxies.
\end{abstract}

\keywords{Barred spiral galaxies (136); Spiral galaxies (1560); Disk galaxies (391); Galaxy bars (2364); Galaxy disks (589); Galaxy kinematics (602); Galaxy rotation curves (619); Galaxy structure (622)}

\section{Introduction}\label{sec:intro}

Stellar bars are ubiquitous in disk galaxies, with approximately two-thirds of nearby disks classified as barred when weak bars are included \citep[e.g.,][]{deVaucouleurs91,Eskridge00,Menendez07,Buta15,Diaz16}. Bars exert gravitational torques that redistribute angular momentum among stars and gas, reshape galactic disks, and drive gas toward galactic centers \citep[e.g.,][]{Athanassoula92,Athanassoula03,Maciejewski02,Bournaud05,Sheth05,Emsellem15,Seo19,Kwak26a,Kwak26b,Kolcu26}. They thus play an important role in the dynamical and secular evolution of disk galaxies \citep[e.g.,][]{Combes93,Debattista06,Gadotti11,Sellwood14}.

The kinematic signature of a bar is often manifested as twisted or S-shaped isovelocity contours in spatially resolved velocity fields of central regions of barred galaxies \citep[e.g.,][]{Bosma78,Huntley78,Peterson78,Peterson80,Pence81,Kormendy83,Pence84,Weliachew88}. The increasing availability of integral field spectroscopic and millimeter-interferometric observations has made it possible to resolve such bar-driven motions in both stars and gas across large samples of nearby galaxies \citep[e.g.,][]{Sanchez12,Bundy15,Gadotti19,Leroy21a,Leroy21b,Emsellem22}. These observations, however, can only provide the \ac{LOS} component of the velocity. Because each \ac{LOS} measurement combines the projected radial and tangential velocities in the disk plane, the two components cannot be separated at a single position without assumptions about their spatial variations. This decomposition is particularly challenging within bars, where large departures from pure rotation complicate the interpretation of projected velocities \citep[e.g.,][]{Salibur26}. A quantitative interpretation of the observed velocity fields therefore requires a kinematic model that connects the projected \ac{LOS} velocities to the underlying in-plane motions. For example, \citet{Maciejewski12} developed a method to recover the radial and tangential velocity components in barred stellar disks from \ac{LOS} velocity fields by exploiting the symmetry of stellar motions about the bar major axis, assuming a thin disk and a steady bar.

A widely used framework for this decomposition is the bisymmetric model of \citet{SS07} \citep[see also][]{Sellwood10,Hallenbeck14,Holmes15,LopezCoba22,Hogarth24}, which represents the bar-driven radial and tangential velocity perturbations as $m=2$ sinusoidal variations tied to a global bar phase:
\begin{subequations}\label{eq:bisymmetric}
\begin{align}
V_R(R,\phi)
&=
-
V_{R,2}(R)
\sin\left[2(\phi-\phi_b)\right]\,,
\label{eq:bisymmetric_radial}\\
V_T(R,\phi)
&=
V_{T,0}(R)
-
V_{T,2}(R)
\cos\left[2(\phi-\phi_b)\right]\,.
\label{eq:bisymmetric_tangential}
\end{align}
\end{subequations}
Here, $V_{T,0}$ is the mean rotation velocity, $V_{R,2}$ and $V_{T,2}$ are the $m=2$ amplitudes of the radial and tangential velocity perturbations, respectively, and $\phi_b$ is the \ac{PA} of the bar in the disk plane. Using simulations of barred galaxies, \citet{Baek25} showed that, although stars belonging to the $x_1$ orbit family exhibit distinct kinematic signatures, the superposition of multiple orbital families smooths out these features,  producing a mean stellar velocity field that is well approximated by sinusoidal variations.

The bisymmetric model, however, cannot fully capture the nonsinusoidal structure of gas motions. Unlike collisionless stars, gas can develop shocks and narrow streaming features along bars and dust lanes \citep[e.g.,][]{Roberts79,Athanassoula92,Regan99,Maciejewski02,Kim12c,Sormani18}. In \citet[][hereafter Paper I]{Baek26}, we showed using simulations and controlled mock observations that shock-associated gas motions depart systematically from the sinusoidal azimuthal variations assumed by the bisymmetric model. We therefore introduced the \textit{barflow} model as a more flexible framework for describing bar-driven gas motions.

Defining $\varphi_s \equiv\phi-\phi_s(R)$ as the azimuth measured relative to the local kinematic phase angle $\phi_s(R)$, the \textit{barflow} model expresses the radial and tangential velocities as
\begin{subequations}\label{eq:barflow}
\begin{align}
V_R(R,\phi)
&=
\Delta V_R(R)\,
f\!\left[\alpha(R),\varphi_s\right]\,,
\label{eq:barflow_radial}\\
V_T(R,\phi)
&=
V_{\mathrm{rot}}(R)
+
\Delta V_T(R)\,
g\!\left[\beta(R),\varphi_s\right]\,.
\label{eq:barflow_tangential}
\end{align}
\end{subequations}
Here, $V_{\mathrm{rot}}$ is the azimuthally averaged tangential velocity, while $\Delta V_R$ and $\Delta V_T$ are the amplitudes of the radial and tangential velocity perturbations, respectively. The radial dependence of $\phi_s(R)$ allows the kinematic streaming pattern to change its orientation with radius.
The parameters $\alpha, \beta \in (0,1)$ control the azimuthal shapes of the velocity perturbations. In the limit $\alpha,\beta\rightarrow 0$, the model reduces to sinusoidal $m=2$ variations, whereas increasing values of $\alpha$ and $\beta$ produce progressively sharper sawtooth-like radial and arch-like tangential velocity profiles, respectively (see Figure 11 of \citetalias{Baek26}). To account for differences in gas motions on opposite sides of the bar, we also introduce an asymmetry parameter $\mathcal A$. The functional forms of $f$ and $g$ and the implementation of $\mathcal A$ are described in \autoref{sec:analysis}.

Following common usage in kinematic studies of barred galaxies \citep[e.g.,][]{SS07,Sellwood10,LopezCoba22}, we refer to the departures from pure rotation at $V_{\mathrm{rot}}$, namely $V_R$ and $V_T-V_{\mathrm{rot}}$, as noncircular motions. Since $V_{\mathrm{rot}}$ is a model-dependent estimate obtained under the assumptions of the \textit{barflow} model, it need not coincide with the true circular velocity set by the gravitational potential, and noncircular motions in this paper should be understood as departures from the modeled $V_{\mathrm{rot}}$, which we nevertheless find to agree with the circular velocities inferred from gravitational potentials within the uncertainties (\autoref{sec:kinematic_model}).

In this work, we present the first observational application of the \textit{barflow} model to gas velocity fields. We analyze the PHANGS--MUSE $\mathrm{H}\alpha$ velocity fields of four barred galaxies to infer their radial and tangential gas motions separately. Our primary goals are to quantify the amplitudes and azimuthal shapes of the bar-driven noncircular gas motions on the deprojected plane, and to examine how they depend on bar strength. We further combine the recovered radial velocities with molecular gas surface densities derived from PHANGS--ALMA CO(2--1) integrated-intensity maps to estimate the instantaneous net radial mass flux across the bars. These estimates can help assess how bars supply gas for nuclear star formation and contribute to the secular evolution of disk galaxies \citep[e.g.,][]{Maciejewski02,Kormendy04,Emsellem15,Sormani23}.

The remainder of this paper is organized as follows. \autoref{sec:data} describes the PHANGS--MUSE and PHANGS--ALMA data and the properties of the galaxy sample. \autoref{sec:analysis} details the fitting procedure using the \textit{barflow} model and the estimation of parameter uncertainties. \autoref{sec:result} presents the results of modeling the gas velocity fields, the relation between noncircular gas motions and bar strength, and the instantaneous net radial mass fluxes of molecular gas. \autoref{sec:discussion} assesses the effects of the adopted kinematic model and gas tracer. Finally, \autoref{sec:summary} summarizes our main conclusions.

\begin{deluxetable*}{lcccccccccc}
\tablecaption{
Basic Properties of the Sample Galaxies
\label{tab:galaxy_properties}
}
\tablehead{
\colhead{Galaxy} &
\colhead{R.A.} &
\colhead{Dec.} &
\colhead{$D$} &
\colhead{$\phi'_d$} &
\colhead{$i$} &
\colhead{$\phi'_b$} &
\colhead{$A_2 / A_0$} &
\colhead{$R_b$} &
\colhead{Scale} &
\colhead{Copt PSF} \\
\colhead{} &
\colhead{[deg]} &
\colhead{[deg]} &
\colhead{[Mpc]} &
\colhead{[deg]} &
\colhead{[deg]} &
\colhead{[deg]} &
\colhead{} &
\colhead{[arcsec]} &
\colhead{[pc/arcsec]} &
\colhead{[arcsec]} \\
\colhead{(1)} &
\colhead{(2)} &
\colhead{(3)} &
\colhead{(4)} &
\colhead{(5)} &
\colhead{(6)} &
\colhead{(7)} &
\colhead{(8)} &
\colhead{(9)} &
\colhead{(10)} &
\colhead{(11)}
}
\startdata
NGC 1512 &
60.97557 &
$-43.34872$ &
18.8 &
261.9 &
42.5 &
43.1 &
0.47 &
80.1 &
91.3 &
1.25 \\
NGC 3627 &
170.06252 &
12.99150 &
11.3 &
173.1 &
57.3 &
157.2 &
0.71 &
67.2 &
54.9 &
1.05 \\
NGC 4303 &
185.47888 &
4.47374 &
17.0 &
312.4 &
23.5 &
179.0\tablenotemark{a} &
0.55 &
37.7 &
82.4 &
0.78 \\
NGC 4535 &
188.58459 &
8.19797 &
15.8 &
179.7 &
44.7 &
47.2 &
0.52 &
38.1 &
76.5 &
0.56
\enddata
\tablecomments{
(1) Galaxy name. (2) and (3) Photometric galaxy center \citep{Lang20}. (4) Distance \citep{Anand21}. (5) Disk PA inferred from CO(2--1) kinematics \citep{Lang20}. (6) Inclination angle \citep{Lang20}. (7) Bar \ac{PA} from 3.6 $\mu$m images \citep{Salo15}. (8) Bar strength \citep{Diaz16}. (9) Bar length \citep{Herrera15}. (10) Physical scale at the adopted distance \citep{Emsellem22}. (11) FWHM of the Gaussian PSF of the homogenized (copt) PHANGS--MUSE mosaic \citep{Emsellem22}.
}
\tablenotetext{a}{Because no 3.6 $\mu$m-based bar \ac{PA} is available for NGC 4303, we adopt the value reported by \citet{Erwin04}.}
\end{deluxetable*}

\section{Data}\label{sec:data}

In this study, we analyze four barred galaxies: NGC 1512, NGC 3627, NGC 4303, and NGC 4535. These galaxies are selected based on the complete spatial coverage of their bars in the \ac{LOS} velocity fields, moderate disk inclinations ($20^{\circ} < i < 70^{\circ}$), and well-constrained disk geometries, bar lengths, and bar strengths reported in the literature. The main properties of the four galaxies are summarized in \cref{tab:galaxy_properties}.

For the gas kinematics, we use the mosaicked, resolution-optimized (``copt'') PHANGS--MUSE data products \citep{Emsellem22}. Each mosaic has a spatially homogenized \ac{PSF}, with a \ac{FWHM} ranging from $0.56\arcsec$ to $1.25\arcsec$ across our sample. Our analysis is based on the $\mathrm{H}\alpha$ \ac{LOS} velocity maps and their associated uncertainty maps. The spectral resolution near $\mathrm{H}\alpha$ is approximately $50\kms$.
A detailed description of the the PHANGS--MUSE data products is provided by \citet{Emsellem22}.

We also derive the molecular gas surface density for the same galaxies from the PHANGS--ALMA CO(2--1) integrated-intensity maps and their associated uncertainty maps, produced at the native angular resolution using the strict mask \citep{Leroy21a}. Although PHANGS--ALMA also provides CO velocity maps, the patchy spatial coverage of CO detections is insufficient for our fitting analysis \citep[e.g.,][]{Sheth02,Leroy21a,Kim24b}. We therefore adopt the $\mathrm{H}\alpha$ velocity fields as our kinematic tracer and use the PHANGS--ALMA data solely to characterize the molecular gas distribution.

\section{Analysis}\label{sec:analysis}

\subsection{Line-of-sight Velocity Fitting}\label{sec:los_fitting}

Our analysis follows the general framework adopted in previous studies to model the observed \ac{LOS} velocity fields of barred galaxies \citep[e.g.,][]{Sellwood15,LopezCoba24a,Zanger24}, but employs the \textit{barflow} parameterization for the in-plane radial and tangential velocity components to better model gaseous motions.
We assume that the gas motions are confined to a thin disk; that is, the gas disk is intrinsically flat, has a constant \ac{PA} and inclination, and has no vertical motions. For each galaxy, we adopt a single kinematic center that coincides with the photometric center.
The observed \ac{LOS} velocity can then be expressed in terms of the projected in-plane radial and tangential velocity components.

For each sky-plane position, we subtract the coordinates of the kinematic center and rotate the resulting coordinate offsets by the adopted disk \ac{PA}, $\phi_d'$. The resulting coordinates, $x'$ and $y'$, are aligned with the projected major and minor axes of the disk, respectively. The corresponding deprojected galactocentric radius and azimuth are
\begin{equation}
  R = \left(x'^2 + \frac{y'^2}{\cos^2 i} \right)^{1/2},
  \quad
  \phi = \operatorname{atan2}\left(\frac{y'}{\cos i},x'\right),
\label{eq:deprojected_coordinates}
\end{equation}
where $i$ is the disk inclination and $\phi=0$ is defined along the receding major axis. Throughout this section, primed and unprimed quantities refer to the sky plane and the deprojected galactic plane, respectively.
With this convention, the projected \ac{LOS} velocity field is
\begin{equation}
  V_{\rm LOS} = V_{\rm sys} + \sin i
  \left( V_R \sin\phi + V_T \cos\phi \right),
\label{eq:vlos_projection}
\end{equation}
where $V_{\rm sys}$ is the systemic velocity, and $V_R$ and $V_T$ are the in-plane radial and tangential velocities, respectively.

The dimensionless functions $f$ and $g$
in \cref{eq:barflow} are defined as
\begin{subequations}\label{eq:barflowfg}
\begin{align}
f(\alpha,\varphi_s)
&=
-\frac{1}{\arcsin\alpha}
\arctan\!\left[
\frac{\alpha\sin(2\varphi_s)}
     {1-\alpha\cos(2\varphi_s)}
\right]\,,
\label{eq:radial_func}\\
g(\beta,\varphi_s)
&=
\frac{|\sin^2\varphi_s|^{1-\beta}
-C(\beta)}
{1-C(\beta)}\,,
\label{eq:tangential_func}
\end{align}
\end{subequations}
where $C(\beta)=\Gamma(1.5-\beta)/
[\sqrt{\pi}\Gamma(2-\beta)]$. The functions $f$ and $g$ are $\pi$-periodic, producing two identical azimuthal profiles over $2\pi$. Real galaxies, however, can exhibit departures from bisymmetry, particularly in interacting systems \citep[e.g.,][]{Laine99,Berentzen03}. To account for such asymmetries, we introduce a dimensionless asymmetry parameter, $\mathcal{A} \in (-1,1)$, by remapping the kinematic phase angle $\varphi_s$.

For $\varphi_s \in [0,2\pi)$, the remapped phase angle is defined as
\begin{equation}
  \psi(\varphi_s,\mathcal{A}) =
  \begin{cases}
    \displaystyle \frac{\varphi_s}{1-\mathcal{A}}\,,
    & 0 \leq \varphi_s < \pi(1-\mathcal{A}), \\[6pt]
    \displaystyle \frac{\varphi_s+2\pi\mathcal{A}}{1+\mathcal{A}},
    & \pi(1-\mathcal{A}) \leq \varphi_s < 2\pi\,.
  \end{cases}
\label{eq:asymmetric_phase}
\end{equation}
The asymmetric velocity profiles are obtained by replacing $\varphi_s$ with $\psi(\varphi_s,\mathcal{A})$ in \cref{eq:barflowfg}. The two repetitions of each profile thus span azimuthal ranges of $\pi(1-\mathcal{A})$ and $\pi(1+\mathcal{A})$, respectively, while $\mathcal{A}=0$ recovers the original bisymmetric profile. This extension allows the model to capture asymmetries in the azimuthal spacing of dust lanes and associated streaming motions. The parameter $\mathcal{A}$ is phenomenological and does not specify the physical origin of these asymmetries.

With this angular dependence, we express the modeled \ac{LOS} velocity as
\begin{equation}\label{eq:vlos_barflow}
\begin{split}
  V_{\rm model} = V_{\rm sys} &+ \sin i
  \Big\{ \Delta V_R \, f(\alpha,\psi)\sin\phi  \\
        &+
        \big[ V_{\mathrm{rot}} + \Delta V_T \,
        g(\beta,\psi) \big]\cos\phi \Big\}.
\end{split}
\end{equation}
Note that the phase remapping applies only to the azimuthal profiles of the radial and tangential velocities, while the projection factors $\sin\phi$ and $\cos\phi$ depend only on the physical disk azimuth $\phi$.

We model the observed velocity fields using the tilted-ring method \citep{Begeman89}. Each disk is divided by $K$ concentric rings with equally spaced radii centered on the adopted kinematic center. The kinematic parameters are specified at discrete ring radii \citep[e.g.,][]{Sellwood15,LopezCoba24a}.
We adopt ring spacings of $0.2$, $0.1$, $0.1$, and $0.1 \kpc$ for NGC 1512, NGC 3627, NGC 4303, and NGC 4535, respectively. These spacings exceed the effective spatial resolutions of the corresponding data to avoid fitting unresolved small-scale velocity fluctuations.
The \textit{barflow}-model parameters at the $k$th ring are
\begin{equation}
  \boldsymbol{\theta}_k =
  \left(
    \Delta V_{R,k},
    V_{\mathrm{rot},k},
    \Delta V_{T,k},
    \alpha_k,
    \beta_k,
    \phi_{s,k}
  \right).
\label{eq:ring_parameters_barflow}
\end{equation}
At each pixel, the model velocity is evaluated by linearly interpolating the ring-wise parameters in radius between adjacent rings.

We fix the disk \ac{PA}, $\phi'_d$, and inclination, $i$, to independently determined values from the literature rather than treating them as free parameters. These geometric parameters are degenerate with the velocity components: allowing them to vary during fitting can cause streaming motions to be partially absorbed into changes in the disk geometry, thereby biasing the inferred velocity amplitudes \citep{Schoenmakers97,LopezCoba24a}. This approach assumes that the adopted geometry adequately describes the disk; otherwise, as errors in the disk geometry can introduce spurious kinematic features.
The remaining global free parameters are the systemic velocity $V_{\mathrm{sys}}$ and the asymmetry parameter $\mathcal{A}$. We fit these global parameters simultaneously with the ring-wise kinematic parameters.

For an input dataset containing $N$ valid pixels within the outermost ring radius $R_{\mathrm{max}}$, chosen to ensure adequate coverage of the bar region, we determine the best-fitting values of $N_{\rm params}=6K+2$ parameters by minimizing the penalized least-squares objective
\begin{equation}\label{eq:total_objective}
  Q
  =
  \chi^2_{\rm data}
  +
  \mathcal{P}_{\rm smooth},
\end{equation}
using \texttt{scipy.optimize.least\_squares} \citep{Virtanen20} which implements the trust-region reflective algorithm \citep{Branch99}.

\begin{deluxetable*}{lccccccc}
\tablecaption{
Modeling Results of the Sample Galaxies
\label{tab:galaxy_fitting}
}
\tablehead{
\colhead{Galaxy} &
\colhead{$R_{\mathrm{max}}$} &
\colhead{$\Delta R$} &
\colhead{$N_{\mathrm{params}}$} &
\colhead{$V_{\mathrm{sys}}$} &
\colhead{$\mathcal{A}$} &
\colhead{$\langle \dot{M}_{\mathrm{mol}} \rangle_{R < R_b}$} \\
\colhead{} &
\colhead{[kpc]} &
\colhead{[kpc]} &
\colhead{} &
\colhead{[$\mathrm{km \, s}^{-1}$]} &
\colhead{} &
\colhead{[$\rm M_{\odot} \, \mathrm{yr}^{-1}$]} \\
\colhead{(1)} &
\colhead{(2)} &
\colhead{(3)} &
\colhead{(4)} &
\colhead{(5)} &
\colhead{(6)} &
\colhead{(7)}
}
\startdata
NGC 1512 &
8.8 &
0.2 &
266 &
$893.6_{-0.2}^{+0.3}$ &
$0.019_{-0.011}^{+0.008}$ &
$-0.16_{-0.03}^{+0.03}$ \\
NGC 3627 &
4.5 &
0.1 &
272 &
$717.7_{-2.7}^{+1.8}$ &
$0.079_{-0.059}^{+0.027}$ & 
$-1.46_{-0.72}^{+0.69}$ \\
NGC 4303 &
4.0 &
0.1 &
242 &
$1564.6_{-2.0}^{+2.2}$ &
$0.019_{-0.015}^{+0.016}$ &
$-3.26_{-0.48}^{+0.43}$ \\
NGC 4535 &
4.1 &
0.1 &
248 &
$1957.9_{-1.6}^{+1.4}$ &
$0.049_{-0.027}^{+0.020}$ &
$-0.83_{-0.07}^{+0.07}$
\enddata
\tablecomments{
(1) Galaxy name. (2) Outermost deprojected ring radius. (3) Ring spacing. (4) Number of total free parameters. (5) Best-fit systemic velocity. (6) Best-fit asymmetry parameter. (7) Mean instantaneous net radial mass flux of molecular gas, $\langle \dot{M}_{\rm mol} \rangle_{R < R_b}$, over $R < R_b$. Negative values indicate net inflow.
}
\end{deluxetable*}

\begin{figure*}[t]
\plotone{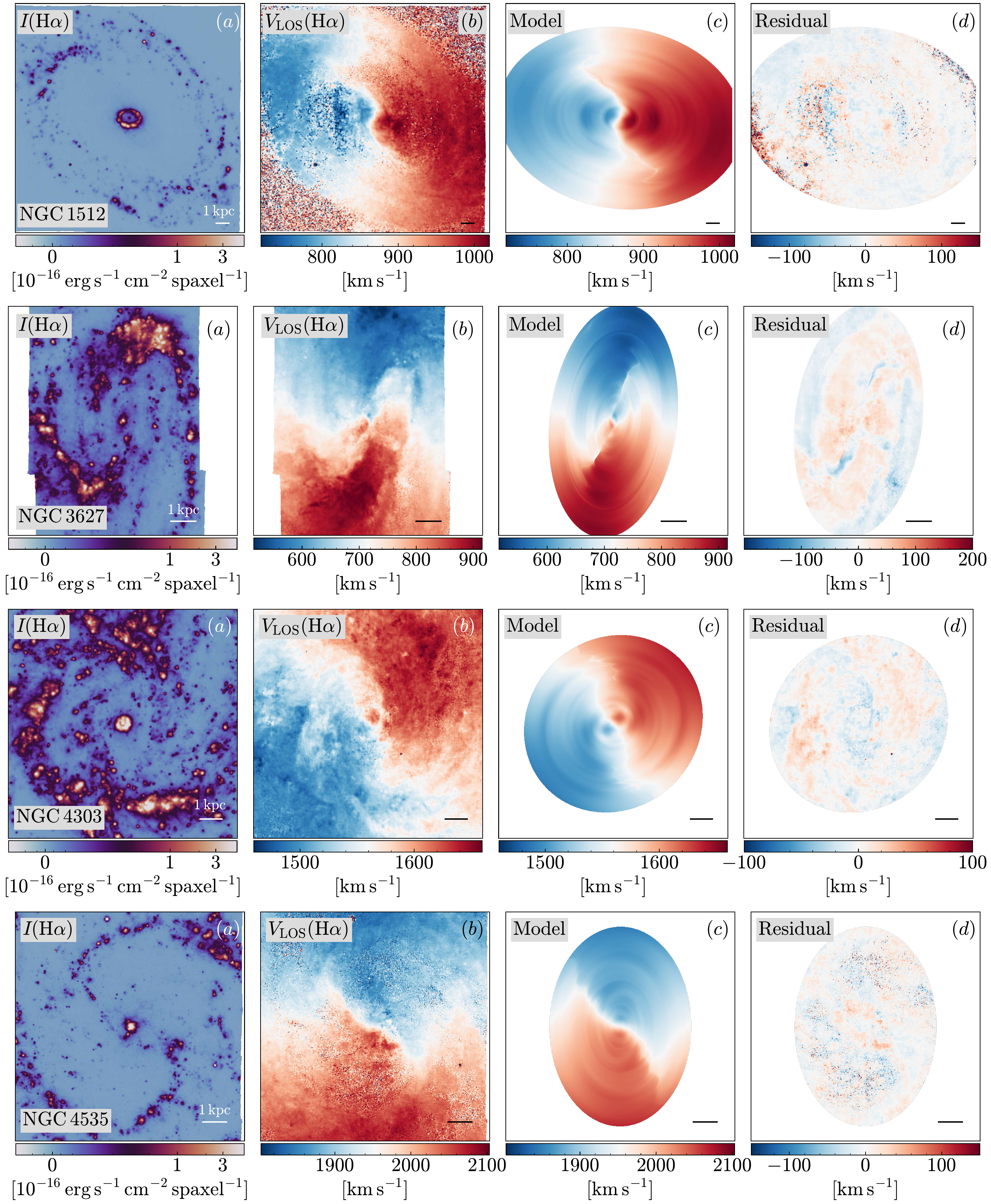}
\caption{Observed and modeled $\mathrm{H}\alpha$ velocity fields for NGC 1512, NGC 3627, NGC 4303, and NGC 4535 from top to bottom. In each row, panels $(a)$--$(d)$ show the $\mathrm{H}\alpha$ intensity map, the observed \ac{LOS} velocity field, the best-fitting \textit{barflow} velocity field, and the residual field ($V_{\rm data}-V_{\rm model}$), respectively. The horizontal scale bars indicate $1\kpc$.
}
\label{fig:combined_LOS}
\end{figure*}

\begin{figure*}[t]
\centering
\includegraphics[width=0.7\linewidth]{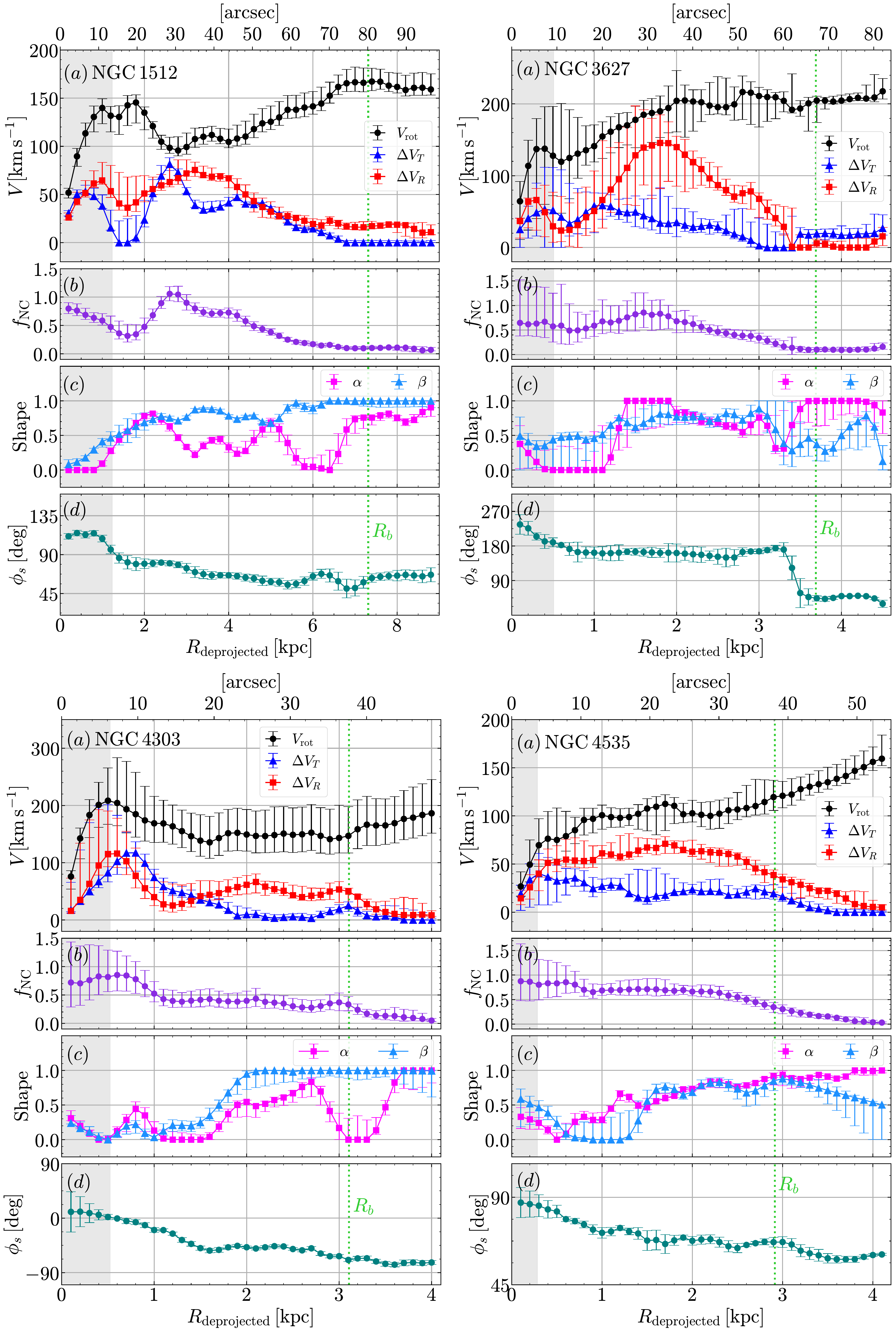}
\caption{Radial profiles of the best-fitting \textit{barflow} parameters for NGC 1512 (top left), NGC 3627 (top right), NGC 4303 (bottom left), and NGC 4535 (bottom right). For each galaxy, panel $(a)$ shows $V_{\mathrm{rot}}$, $\Delta V_T$, and $\Delta V_R$.
Panel $(b)$ shows the normalized noncircular velocity amplitude $f_{\mathrm{NC}}$, panel $(c)$ the shape parameters $\alpha$ and $\beta$, and panel $(d)$ the kinematic phase $\phi_s$. The green vertical dotted lines indicate the bar radii $R_b$, while the gray vertical shaded regions mark the radial extents of the nuclear gas structures \citep{Querejeta21}.
}
\label{fig:combined_parameters}
\end{figure*}

The first term in \cref{eq:total_objective} measures the discrepancy between the observed and modeled velocity fields:
\begin{equation}\label{eq:chi_square_data}
  \chi^2_{\rm data} = \sum_{n=1}^{N}
  \left(
    \frac{V_{n,{\rm data}}-V_{n,{\rm model}}}{\sigma_n}
  \right)^2,
\end{equation}
where $V_{n,{\rm data}}$ and $V_{n,{\rm model}}$ are the observed and modeled \ac{LOS} velocities at the $n$th pixel, respectively. The uncertainty assigned to each pixel is the quadrature sum of the measurement uncertainty of \ac{LOS} velocity data and an intrinsic dispersion term:
\begin{equation}\label{eq:objective_sigma}
  \sigma_n^2
  =
  \sigma_{n,{\rm data}}^2+\sigma_{\rm int}^2.
\end{equation} 
We adopt $\sigma_{\rm int}=10\kms$ to account for unresolved turbulent and other small-scale motions in the $\mathrm{H}\alpha$-emitting \ac{ISM} that are not captured by the large-scale kinematic model. This term sets a lower limit on the uncertainty assigned to each velocity centroid but does not modify the intrinsic emission-line width.

The second term in \cref{eq:total_objective} is a smoothness penalty based on the second finite differences of the ring-wise parameters \citep[e.g.,][]{Sellwood10}: 
\begin{equation}\label{eq:smoothing_penalty}
  \mathcal{P}_{\rm smooth}
  =
  \lambda
  \sum_{q}
  \sum_{k=2}^{K-1}
  \left(
    \frac{q_{k-1}-2q_k+q_{k+1}}{s_q}
  \right)^2.
\end{equation}
Here $q \in \{ \phi_s, \Delta V_R, V_{\mathrm{rot}}, \Delta V_T, \alpha, \beta \}$ denotes each of the six ring-wise parameters, and $s_q$ is the characteristic scale used to normalize its second finite differences.
We set the overall smoothing strength to 
\begin{equation}\label{eq:effective_smoothing_strength}
  \lambda
  \equiv
  10^{-3}\frac{N}{K-2},
\end{equation}
where $N$ is the number of valid data pixels and $K-2$ is the number of second-difference terms for each parameter profile. This normalization makes the smoothing penalty scale with the number of valid pixels, as does $\chi^2_{\rm data}$, while accounting for the number of radial smoothing constraints.

We choose the scales $s_q$ and the coefficient $\lambda$ to suppress isolated ring-to-ring fluctuations while preserving large-scale radial trends. Varying these regularization parameters by factors of a few does not substantially alter the fitted parameter profiles. The smoothing penalty thus stabilizes parameters that are poorly constrained in individual rings without imposing a prescribed radial profile.

\subsection{Parameter Uncertainty Estimation}\label{sec:error_estimation}

We estimate uncertainties in the best-fitting global and ring-wise parameters using bootstrap resampling \citep{Efron79}. To account for possible heteroscedastic errors associated with localized \ac{ISM} turbulence and stellar-feedback processes, we adopt a wild-bootstrap procedure \citep[e.g.,][]{Wu86,Liu88}. After obtaining the best-fitting model, we define the residual at the $n$th fitted pixel as
\begin{equation}
  r_n = V_{n,{\rm data}} - V_{n,{\rm model}}.
\end{equation}
For the $m$th bootstrap realization, we construct a synthetic \ac{LOS} velocity map as
\begin{equation}\label{eq:wild_bootstrap}
  V_{n,{\rm syn}}^{m} = V_{n,{\rm model}} + w_n^m r_n,
\end{equation}
where $w_n^m$ independently takes a value of $+1$ or $-1$ at each pixel, each with a probability of $0.5$. We refit each synthetic velocity map using the same fitting procedure and assumptions as for the original data. We then estimate the $1\sigma$ uncertainties of the fitted parameters from the distribution of best-fitting values obtained from $N_{\rm boot}=10^3$ bootstrap realizations.

\section{Results}\label{sec:result}

\subsection{Modeling Results}\label{sec:modeling_result}

\Cref{fig:combined_LOS} illustrates the observed $\mathrm{H}\alpha$ \ac{LOS} velocity fields with the best-fitting models and their residuals for the four galaxies. The models reproduce both the global velocity gradients and the S-shaped isovelocity patterns across the bars. The residual maps show no prominent coherent structures on the scale of the bars, although localized residuals remain. This suggests that the models capture the dominant projected kinematic patterns. \Cref{fig:combined_parameters} presents the radial profiles of the ring-wise parameters, and \cref{tab:galaxy_fitting} summarizes the fitting results.

Across our sample, the radial perturbation amplitude, $\Delta V_R$, generally exceeds the tangential perturbation amplitude, $\Delta V_T$. Both amplitudes typically peak around $R \sim 0.5R_b$ and decline toward $R_b$, indicating weaker noncircular streaming motions near the bar end.

To quantify the combined perturbation amplitude relative to the mean rotation velocity $V_{\mathrm{rot}}$, we define the normalized noncircular perturbation amplitude as
\begin{equation}\label{eq:fNC}
    f_{\mathrm{NC}}(R) \equiv
    \frac{\sqrt{\Delta V_R^2(R)+\Delta V_T^2(R)}}
    {V_{\mathrm{rot}}(R)}
\end{equation}
\citep{LopezCoba22,Kim24a,Baek25}. 
In parts of the bar, $f_{\mathrm{NC}}$ approaches unity, indicating that the combined amplitude of noncircular velocity perturbations becomes comparable to $V_{\mathrm{rot}}$. Noncircular motions therefore cannot generally be treated as small corrections to the mean rotation in the bar region and must be accounted for when interpreting the gas kinematics.

The \textit{barflow} model also constrains the azimuthal shapes of the noncircular motions. Over most of the radial range, the lower bounds of the $1\sigma$ confidence intervals for $\alpha$ and $\beta$ remain above zero. Because the limit $\alpha, \beta \rightarrow 0$ corresponds to the sinusoidal velocity profiles, these results suggest  significant departures from purely sinusoidal velocity profiles. The kinematic phase angle, $\phi_s$, also varies systematically with radius, consistent with a curved locus of the bar-driven streaming motions \citep[e.g.,][]{Wada94,Kim12a,Kim12b} rather than a fixed global phase. Such curvature is also consistent with the curved dust lanes observed in barred galaxies, whose shapes depend on the bar properties \citep[e.g.,][]{Athanassoula92,Knapen02,Comeron09}.

Regarding angular asymmetry, NGC 3627 has the largest best-fitting $|\mathcal{A}|$ in our sample (see \cref{tab:galaxy_fitting}), possibly related to its interaction with NGC 3628 \citep[e.g.,][]{Wu22}. In contrast, NGC 1512 has a relatively small $|\mathcal{A}|$, despite its interaction with NGC 1510 \citep{Koribalski09}.
NGC 4303 also shows a small asymmetry, although a recently reported stellar stream suggests past satellite accretion \citep{Romanowsky25}. NGC 4535 exhibits an intermediate asymmetry, with no recent interaction with a companion reported to our knowledge. These variations in angular asymmetry may reflect differences in encounter geometry and interaction stage \citep[e.g.,][]{McElroy22}.

Interactions, however, are not the only possible source of asymmetry. Stochastic differences in how gas populates orbital phases and streaming structures on opposite sides of the bar, together with the uneven contributions of individual bright emitting regions, may also produce asymmetries in the sampled velocity field \citep[e.g.,][]{Sormani18,Tress20}. The inferred asymmetries may therefore reflect both external perturbations and intrinsic, time-dependent gas structure and dynamics. Because $\mathcal{A}$ provides only a phenomenological description of the angular asymmetry of the streaming pattern, and our velocity fields capture a single epoch, we cannot disentangle these contributions.

\subsection{Noncircular Gas Motions and Bar Strength}\label{sec:correlation}

\begin{figure}[t]
\plotone{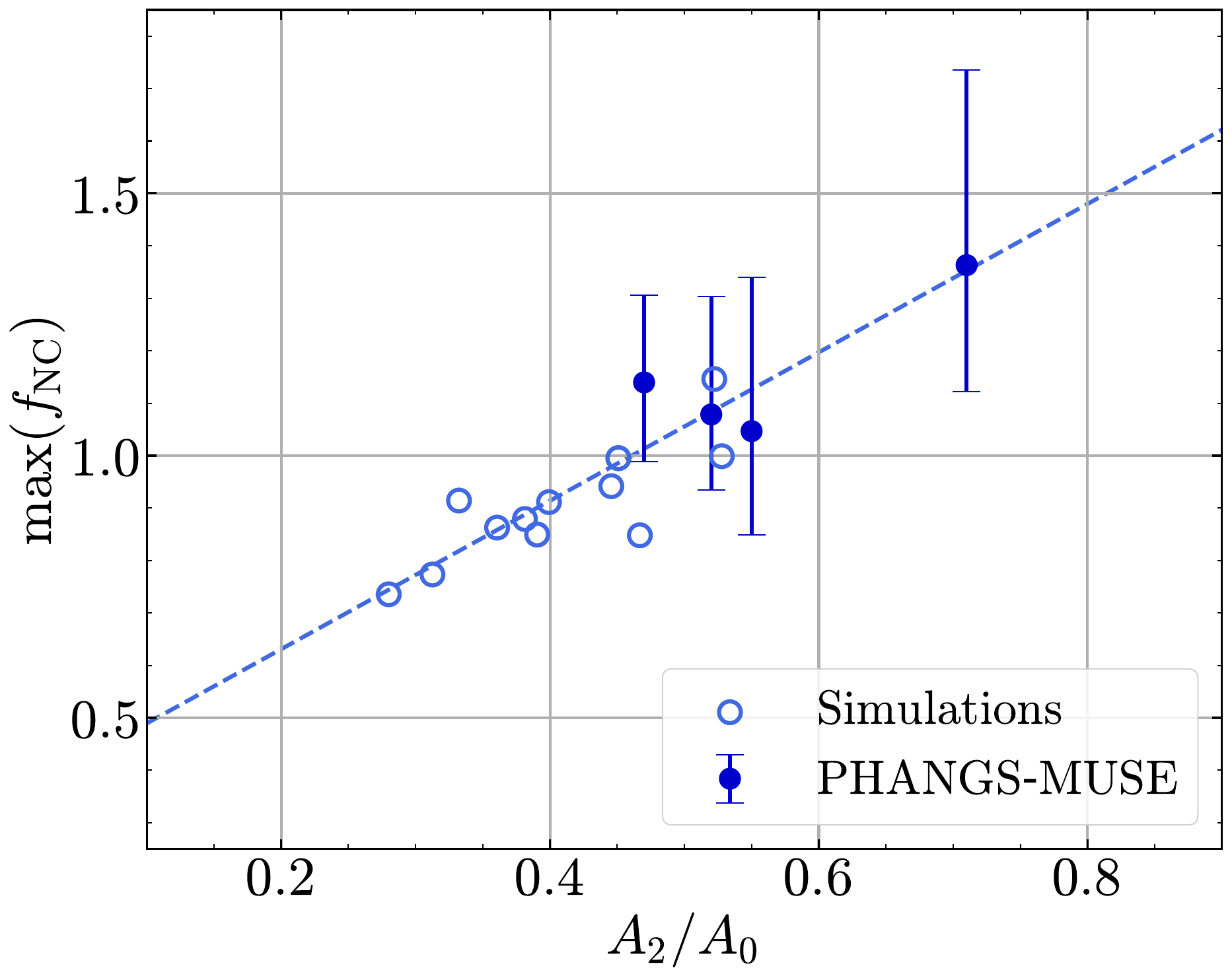}
\caption{
Maximum normalized amplitudes of noncircular gas motions, $\max(f_{\mathrm{NC}})$, measured over $0.2 \le R / R_b \le 0.8 $, as a function of bar strength, $A_2/A_0$.
Open circles represent simulated galaxies, while filled circles give median estimates for observed galaxies, with error bars indicating the $1\sigma$ confidence intervals derived from Monte Carlo sampling.
The dashed line shows the best-fitting linear relation, \cref{eq:corr_gas}, derived from the simulation data alone.
}
\label{fig:corr_barflow}
\end{figure}

We next examine how the amplitude of noncircular gas motions depends on bar strength. \Cref{fig:corr_barflow} shows the maximum normalized amplitude of noncircular motions, $\max(f_{\mathrm{NC}})$, as a function of bar strength, $A_2/A_0$. We determine the maximum over the radial range $0.2 \le R/R_b \le 0.8$.\footnote{Following \citet{Kim24a}, we adopt these radial limits to minimize the contamination from nuclear gas structures and outer rings or spiral arms.} Filled circles represent the measurements for the four PHANGS--MUSE galaxies in our sample,\footnote{For each observed galaxy, we estimate $\max(f_{\mathrm{NC}})$ and its uncertainty by propagating the uncertainties in the fitted parameters through Monte Carlo sampling.} while open circles denote direct measurements from high-resolution galaxy simulations in the SMUGGLE-Ring project \citep{Kwak26a,Kwak26b}. The simulations are described in \autoref{sec:appendix_sim}.

In the simulations, $\max(f_{\mathrm{NC}})$ increases approximately linearly with $A_2/A_0$ over the range $0.25\lesssim A_2/A_0 \lesssim 0.55$. The best-fitting linear relation for the simulated gas motions is
\begin{equation}\label{eq:corr_gas}
    \max(f_{\mathrm{NC}})
    =
    1.42(A_2/A_0) + 0.35\,.
\end{equation}
Note that the PHANGS--MUSE measurements are broadly consistent with this relation, including its extrapolation to higher bar strengths, within their uncertainties. These results suggest that stronger bars are associated with larger normalized amplitudes of noncircular gas motions.

This trend is qualitatively consistent with the stellar-kinematic results of \citet{Kim24a}, who similarly found that stronger bars are associated with larger noncircular stellar motions. We discuss the quantitative differences between the gaseous and stellar responses in \autoref{sec:stars}.

\subsection{Instantaneous Molecular Gas Flow}\label{sec:molecular_flow}

\begin{figure*}[t]
\plotone{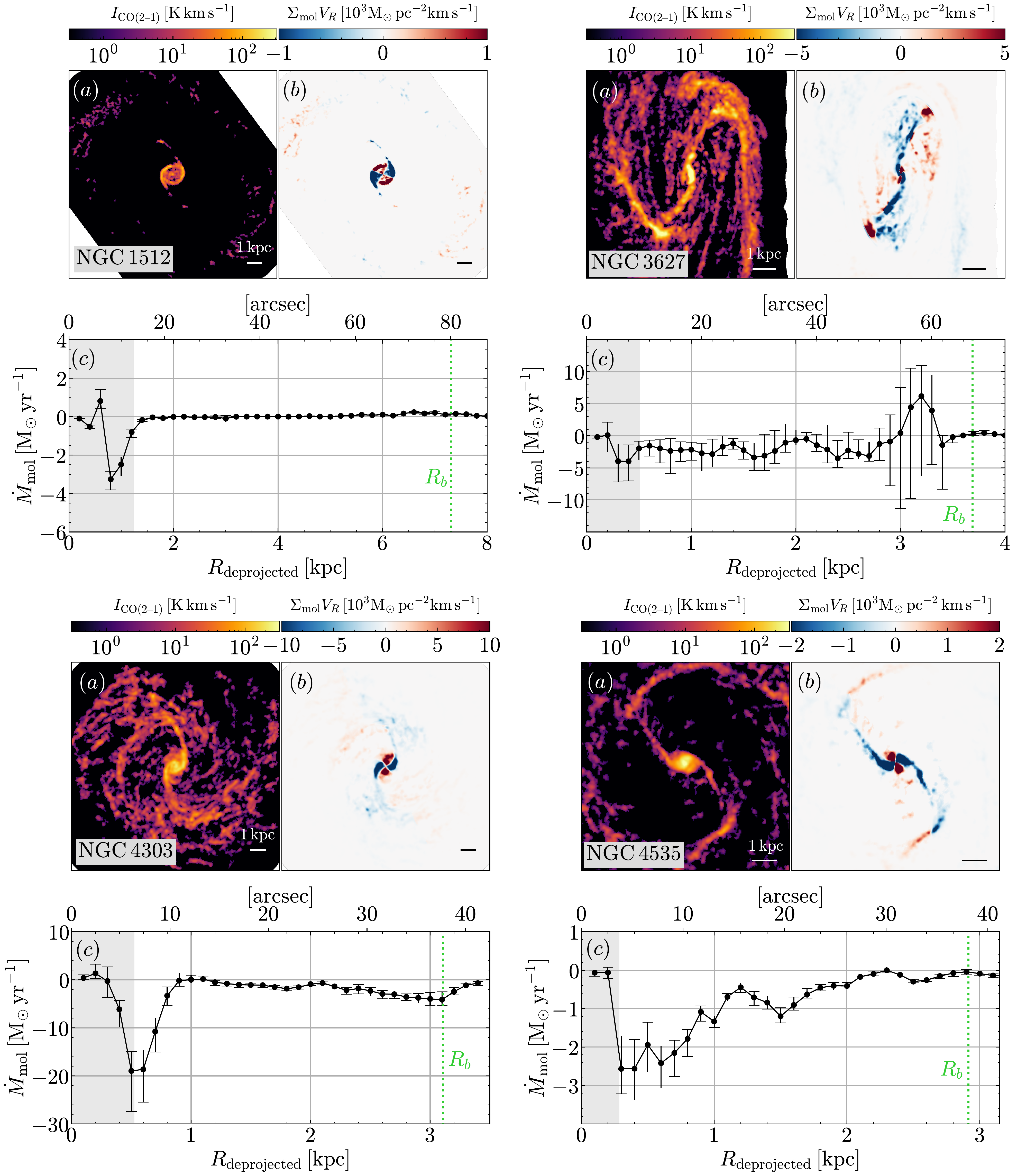}
\caption{
CO(2--1) emission maps and instantaneous radial transport of molecular gas in NGC 1512 (top left), NGC 3627 (top right), NGC 4303 (bottom left), and NGC 4535 (bottom right). For each galaxy, panel $(a)$ shows the PHANGS–ALMA CO(2–1) integrated-intensity map, panel $(b)$ shows the pixel-wise product $\Sigma_{{\rm mol}}V_R$, and panel $(c)$ shows the instantaneous net radial mass flux of molecular gas, $\dot{M}_{\rm mol}$. Negative and positive values in panel $(b)$ indicate local inward and outward contributions, respectively, while those in panel $(c)$ indicate net inflow and net outflow. The gray shaded regions in panel $(c)$ mark the radial extents of the nuclear gas structures, and the green dotted lines indicate the bar radii, $R_b$.
}
\label{fig:combined_molecular}
\end{figure*}

The recovered radial velocity field allows us to estimate the instantaneous radial transport of molecular gas in barred galaxies. We convert the PHANGS--ALMA CO(2--1) integrated intensity into the molecular gas surface density using 
\begin{equation}
    \Sigma_{\mathrm{mol}}
    =
    \alpha_{\mathrm{CO}}^{1\mbox{-}0}
    R_{21}^{-1}
    I_{\mathrm{CO}(2\mbox{-}1)}
    \cos i ,
    \label{eq:sigma_mol}
\end{equation}
where $i$ is the disk inclination. We adopt a CO(1--0) conversion factor of $\alpha_{\mathrm{CO}}^{1\mbox{-}0} = 4.35\Msun\,\mathrm{pc}^{-2} (\mathrm{K\,km\,s^{-1}})^{-1}$ and a CO(2--1)--to--CO(1--0) line ratio of $R_{21}=0.65$ \citep{Bolatto13,Leroy13,denBrok21}.  We then calculate the instantaneous net radial mass flux of molecular gas as
\begin{equation}
\dot{M}_{\rm mol}(R) =
\int \Sigma_{\rm mol}(R,\phi)V_R(R,\phi)R\,d\phi.
\label{eq:mdot}
\end{equation}
With this sign convention, negative and positive values of $\dot{M}_{\rm mol}$ indicate net inflow and outflow, respectively.
Here, ``net'' refers to the signed sum of the inward and outward contributions around a circular boundary at a single epoch; it does not imply a temporal average. Because the modeled $V_R$ has a nearly zero azimuthal mean, a nonzero $\dot{M}_{\rm mol}$ arises from the azimuthal correlation between $\Sigma_{\rm mol}$ and $V_R$, i.e., from gas being concentrated where it moves inward, as along the bar dust lanes. Gas on closed orbits without dissipation would yield no net transport when averaged over an orbit. As illustrated in \autoref{sec:appendix_mdot_time}, the instantaneous radial mass flux in a simulated barred galaxy varies substantially in both magnitude and sign on timescales comparable to or shorter than the local orbital period, so that a single-epoch estimate can differ from the time-averaged inflow rate even in sign.

\Cref{fig:combined_molecular} presents the CO(2--1) integrated-intensity maps, the pixel-wise product $\Sigma_{\rm mol}V_R$, and the resulting net radial mass-flux profiles for all four galaxies. The $\Sigma_{\rm mol}V_R$ maps reveal inward-moving molecular gas consistent with streaming along the bar dust lanes. Although the radial profiles are nonmonotonic, all four galaxies exhibit their strongest net inward transport in the inner regions of the bars.
The peak instantaneous net inflow rates are $\sim 20\Msun\,\mathrm{yr}^{-1}$ in NGC 4303 and $\sim 2$--$4\Msun\,\mathrm{yr}^{-1}$ in the other three galaxies, while the rates averaged over $R < R_b$ range from $\sim 0.2$ to $3.3\Msun\,\mathrm{yr}^{-1}$ (\cref{tab:galaxy_fitting}). These values characterize the net inward mass flux at a single epoch and may differ substantially from time-averaged inflow rates.

Despite local reversals in the net radial mass flux, the overall pattern is consistent with molecular gas being supplied to nuclear structures along the bar dust lanes \citep{Sormani19,Sormani23}. In NGC 3627, as the visually estimated bar length \citep{Herrera15} includes part of the spiral arms, the positive net flux at $R \simeq 3.2\kpc$ may reflect streaming motions associated with the spiral arms \citep[e.g.,][]{Kim14,Seo14}. In NGC 4303, the weak positive feature at $R\simeq1\kpc$ may arise from gas that overshoots the nuclear region after streaming inward along the dust lanes. However, this interpretation remains tentative because the net flux in NGC 4303 is consistent with zero within the uncertainties.

Inside the radii of peak inflow, the instantaneous inflow rates generally decrease toward the galactic centers, possibly due to interactions between the inflowing gas and nuclear gas structures \citep[e.g.,][]{Sormani19ET,Hatchfield21}. In addition, stellar feedback associated with nuclear star formation can drive expanding shells, turbulent motions, and outflows \citep[e.g.,][]{Leaman19,Moon23,Egorov23}. These processes may introduce localized velocity components that are not captured by the coherent, large-scale streaming motions assumed in the \textit{barflow} model.

Previous observational studies provide complementary estimates of molecular gas transport in nearby galaxies. Using stellar gravitational torques weighted by the observed gas distribution, \citet{Haan09} inferred both inward and outward transport in seven NUGA galaxies. For systems exhibiting net inflow, their estimated molecular gas inflow rates range approximately from $0.01$ to $23\Msun\,\mathrm{yr}^{-1}$.
For NGC 3627, their analysis indicates inflow over $R \simeq 0.7$--$2.8\kpc$, qualitatively consistent with the inward transport inferred in our analysis.
For NGC 1365, \citet{Elmegreen09} estimated a substantially higher inflow rate of approximately $44\Msun\,\mathrm{yr}^{-1}$ through the two dust lanes toward the central kiloparsec. Their estimate was based on the molecular gas column density, dust-lane width, and inferred inflow velocity, assuming similar contributions from both lanes. Using dust-lane kinematics, \citet{Sormani19} estimated a time-averaged inflow rate of $2.7^{+1.5}_{-1.7}\Msun\,\mathrm{yr}^{-1}$ toward the Milky Way Central Molecular Zone, and \citet{Sormani23} obtained $3.0\pm2.1\Msun\,\mathrm{yr}^{-1}$ onto the nuclear ring of NGC 1097.

The inflow magnitudes in our sample are of the same order of magnitude as previous estimates, although the underlying quantities are not directly equivalent.
The torque-based values quoted above are inferred from angular-momentum exchange and integrated over radius, whereas the dust-lane-based estimates measure gas transport along identified streams. In contrast, we combine the modeled $\mathrm{H}\alpha$ radial velocity fields with the CO-derived molecular gas surface densities to estimate the instantaneous net radial mass flux across circular boundaries at different radii within the bar, accounting for both inward and outward motions over the full azimuthal range.
Quantitative comparisons therefore require consideration of differences in the estimation method, radial coverage, temporal averaging, and adopted CO-to-$\mathrm{H}_2$ conversion factors.

\section{Discussion}\label{sec:discussion}

\subsection{Impact of the Adopted Kinematic Model} \label{sec:kinematic_model}

Recovering in-plane gas motions from observed velocity fields requires assumptions about the underlying gas kinematics in galactic disks. The simplest rotation-only model assumes purely circular motion and has been used to derive gas rotation curves for samples that include barred galaxies \citep[e.g.,][]{Dicaire08,deBlok08,Lang20}. The widely adopted bisymmetric model additionally includes bar-like radial and tangential velocity perturbations with sinusoidal $m=2$ azimuthal variations \citep[e.g.,][]{SS07,Sellwood10,LopezCoba22}. The \textit{barflow} model further allows nonsinusoidal perturbations and a radially varying kinematic phase to describe gas motions associated with bar shocks and dust lanes \citepalias{Baek26}. The departures from sinusoidal profiles indicated by our fitted $\alpha$ and $\beta$ motivate a comparison of these models in terms of the radial and tangential perturbation amplitudes, the normalized noncircular amplitudes, and the mean rotation velocities.

\begin{figure*}[t]
\plotone{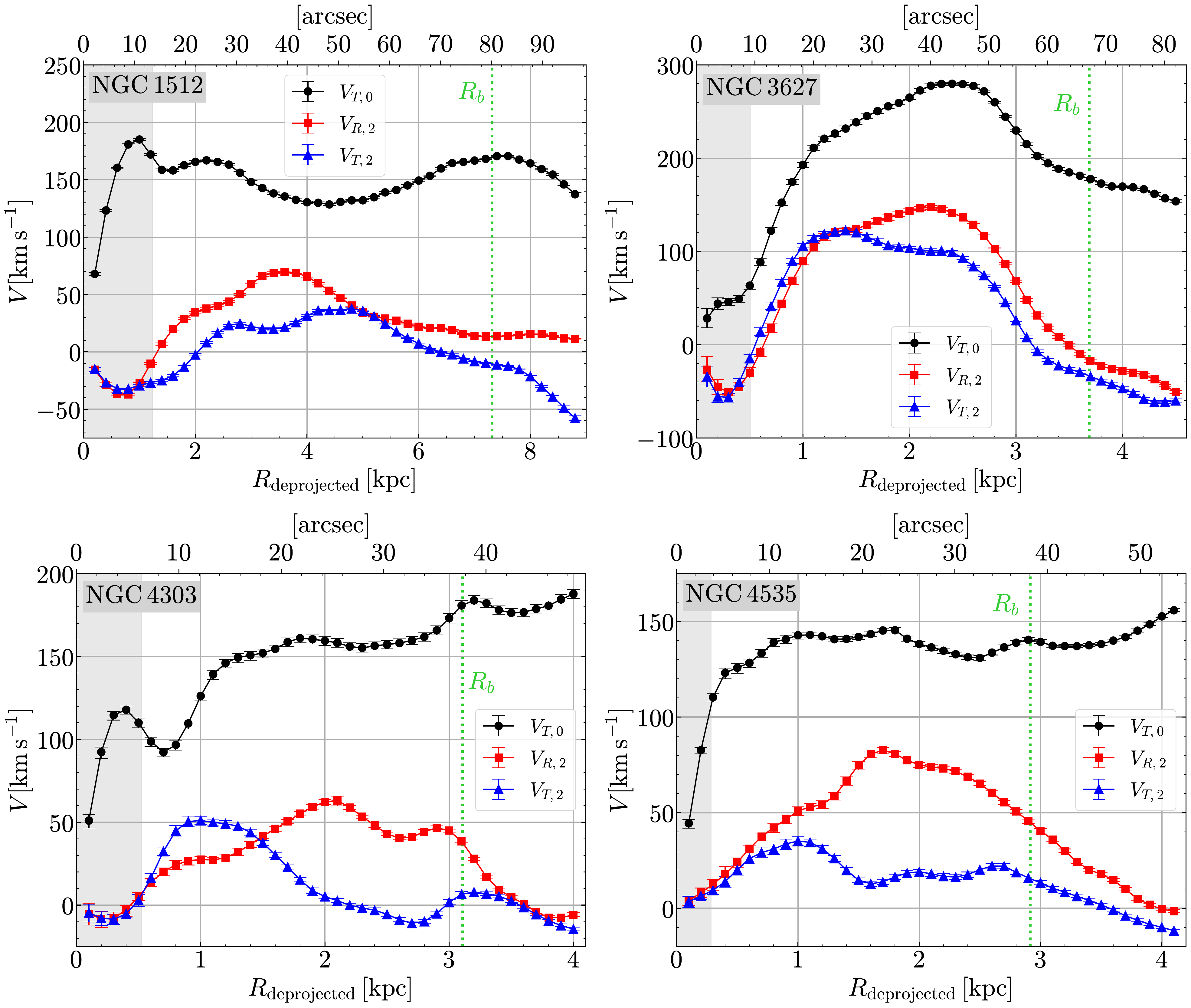}
\caption{
Radial profiles of the best-fitting bisymmetric model parameters for NGC 1512 (top left), NGC 3627 (top right), NGC 4303 (bottom left), and NGC 4535 (bottom right). The green vertical dotted lines indicate the bar radii $R_b$, while the gray shaded regions mark the radial extents of the nuclear gas structures \citep{Querejeta21}.
}
\label{fig:combined_bisym}
\end{figure*}

To assess these effects, we refit the same PHANGS--MUSE $\mathrm{H}\alpha$ velocity fields with the bisymmetric model (\autoref{eq:bisymmetric}), retaining the fitting framework described in \autoref{sec:analysis} and changing only the kinematic prescription. \Cref{fig:combined_bisym} presents the resulting radial parameter profiles. The bisymmetric fits show substantial radial and tangential perturbations, with their relative amplitudes varying with radius and among galaxies.
Except for NGC 4535, the bisymmetric fits generally yield radial and tangential perturbations of comparable amplitudes, although their relative strengths vary with radius.
In contrast, the \textit{barflow} fits typically yield $\Delta V_R \gtrsim \Delta V_T$ (see \autoref{fig:combined_parameters}).
For comparison, \citet{Hogarth24} found radial-to-tangential perturbation amplitude ratios $\lesssim 1$ using a simplified bisymmetric model with radius-independent amplitudes.
Overall, these results suggest that the inferred relative strengths of radial and tangential perturbations depend on the adopted kinematic prescription.

\begin{figure}[t]
\plotone{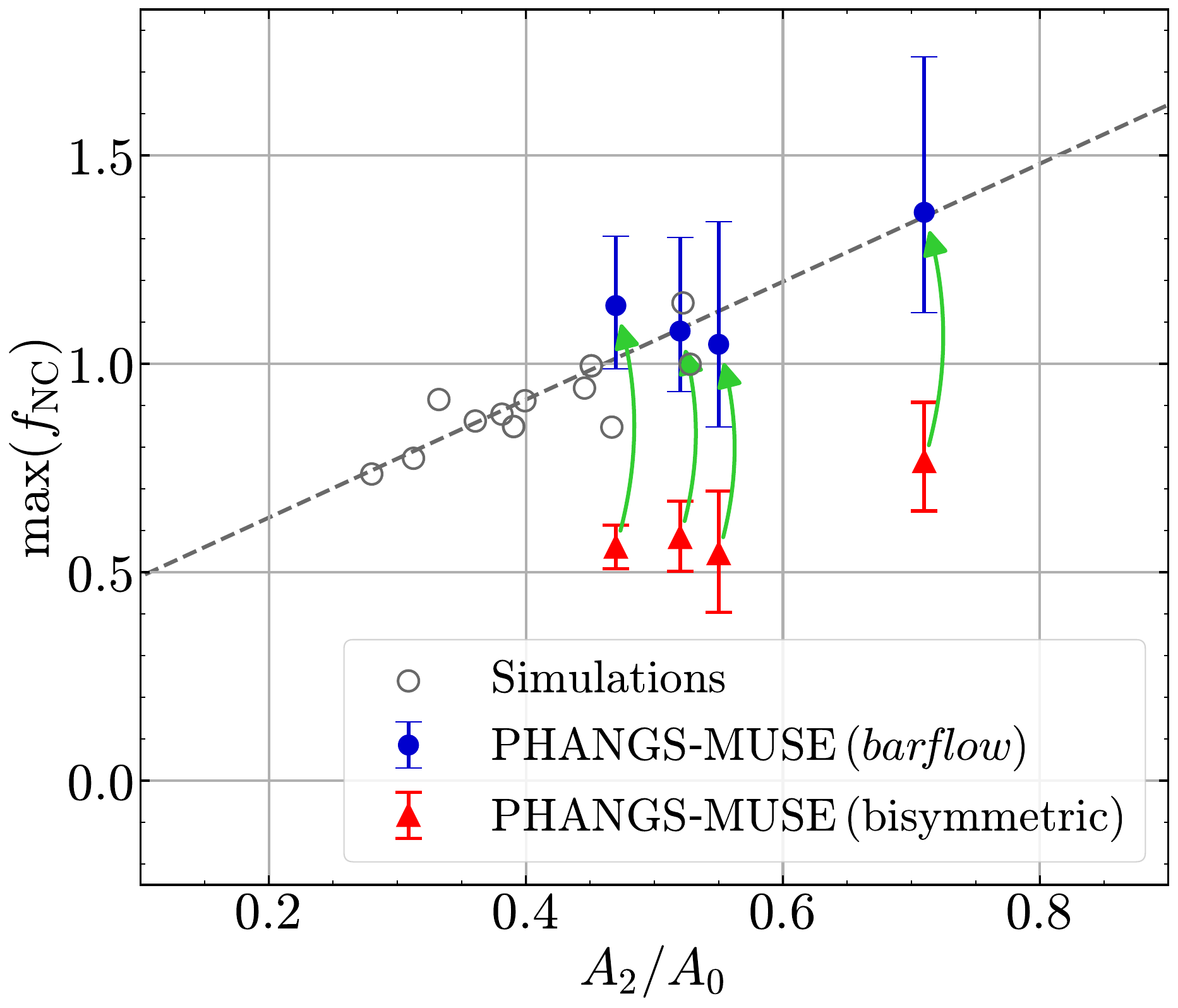}
\caption{
Maximum normalized amplitudes of noncircular gas motions, $\max(f_{\mathrm{NC}})$, within $0.2 \le R / R_b \le 0.8 $, as a function of bar strength, $A_2/A_0$. Open gray circles represent direct measurements from simulations, while filled blue circles and red triangles represent estimates for the PHANGS--MUSE galaxies obtained using the \textit{barflow} and bisymmetric models, respectively. Green arrows connect the two estimates for each galaxy, highlighting the improved agreement with the simulation-based relation achieved with the \textit{barflow} model. The dashed line shows the best-fitting linear relation derived from the simulation measurements alone.
}
\label{fig:corr_comparison}
\end{figure}

\Cref{fig:corr_comparison} compares the maximum values of $f_{\mathrm{NC}}$ obtained with the \textit{barflow} and bisymmetric models.
As discussed in \autoref{sec:correlation}, the \textit{barflow} estimates broadly follow the simulation-derived relations. In contrast, the bisymmetric model systematically yields lower central estimates for all four galaxies, with larger deviations from the simulation-derived relations. This likely reflects its inability to fully capture the sharp, nonsinusoidal velocity variations associated with bar-driven shocks.

\begin{figure*}[t]
\plotone{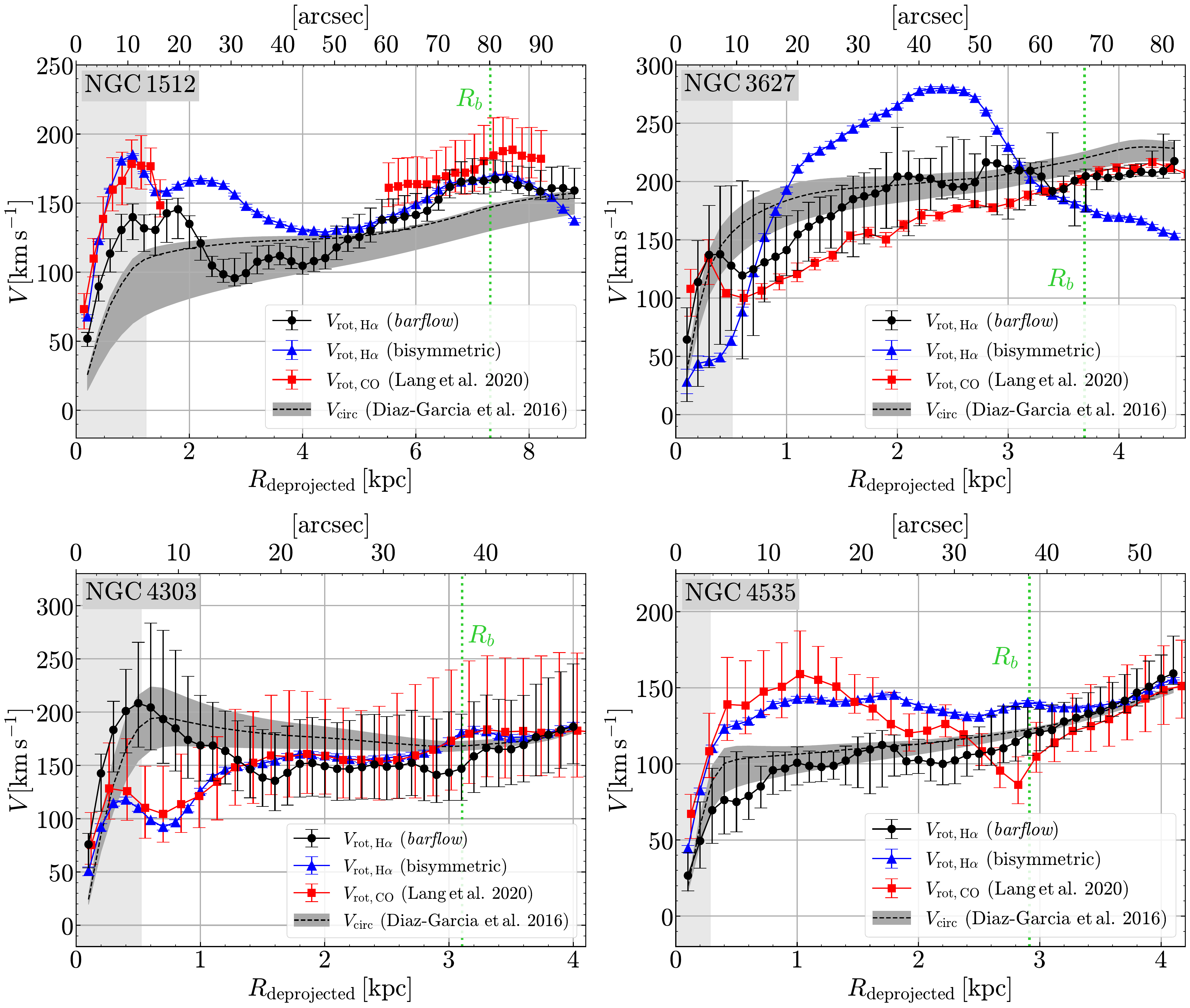}
\caption{
Comparison of the inferred gas rotation profiles for NGC 1512 (top left), NGC 3627 (top right), NGC 4303 (bottom left), and NGC 4535 (bottom right).
Black curves with circular markers and blue curves with triangular markers show the mean rotation velocities inferred from the $\mathrm{H}\alpha$ velocity fields using the \textit{barflow} and bisymmetric models, respectively.
Red curves with square markers show the CO rotation velocities derived under the rotation-only assumption \citep{Lang20}.
Black dashed curves and gray shaded bands indicate the circular velocities inferred from the gravitational potential and their uncertainties \citep{Diaz16}.
Vertical green dotted lines mark the bar radii, $R_b$.
}
\label{fig:combined_vrot}
\end{figure*}

We also compare the inferred mean rotation profiles in \cref{fig:combined_vrot}, which shows the $\mathrm{H}\alpha$ results from the \textit{barflow} and bisymmetric models, the CO rotation curves derived under the rotation-only assumption \citep{Lang20}, and the circular velocity profiles derived from the gravitational potentials \citep{Diaz16}. The mean rotation velocities obtained with the \textit{barflow} model broadly agree with the circular velocities within the uncertainties over much of the radial range. This agreement is consistent with the simulations of barred galaxies \citepalias{Baek26}, in which the mean rotation velocity of gas, but not that of stars, closely follows the circular velocity despite substantial local noncircular motions. In contrast, the bisymmetric and rotation-only profiles show large deviations from the circular velocities in parts of the bar regions, although the magnitude and direction of these deviations vary with radius and among galaxies.

These differences may arise from how the adopted kinematic models separate the projected velocity field into mean rotation and noncircular motions. A rotation-only model cannot explicitly account for bar-driven perturbations, while the bisymmetric model may not adequately capture the nonsinusoidal azimuthal structure of shock-associated gas flows (see Figure 12 of \citetalias{Baek26}). Consequently, discrepancies between the assumed and actual velocity fields may be absorbed into the fitted rotation and, when noncircular terms are included, their amplitudes and phases \citepalias{Baek26}.

Our comparisons demonstrate that both gas rotation curves and bar-driven noncircular amplitudes depend on the adopted kinematic model. The closer agreement of the \textit{barflow} results with the circular velocity estimates and simulation-derived relations suggests an advantage of allowing nonsinusoidal gas motions and a radially varying kinematic phase, but does not by itself establish the accuracy of individual velocity components. These findings highlight the importance of accounting for model-dependent systematic uncertainties when deriving gas rotation curves, quantifying noncircular motions, and investigating the relation between their amplitudes and bar strength.

\subsection{Stellar and Gas Noncircular Motions}
\label{sec:stars}

\begin{figure}[t]
\plotone{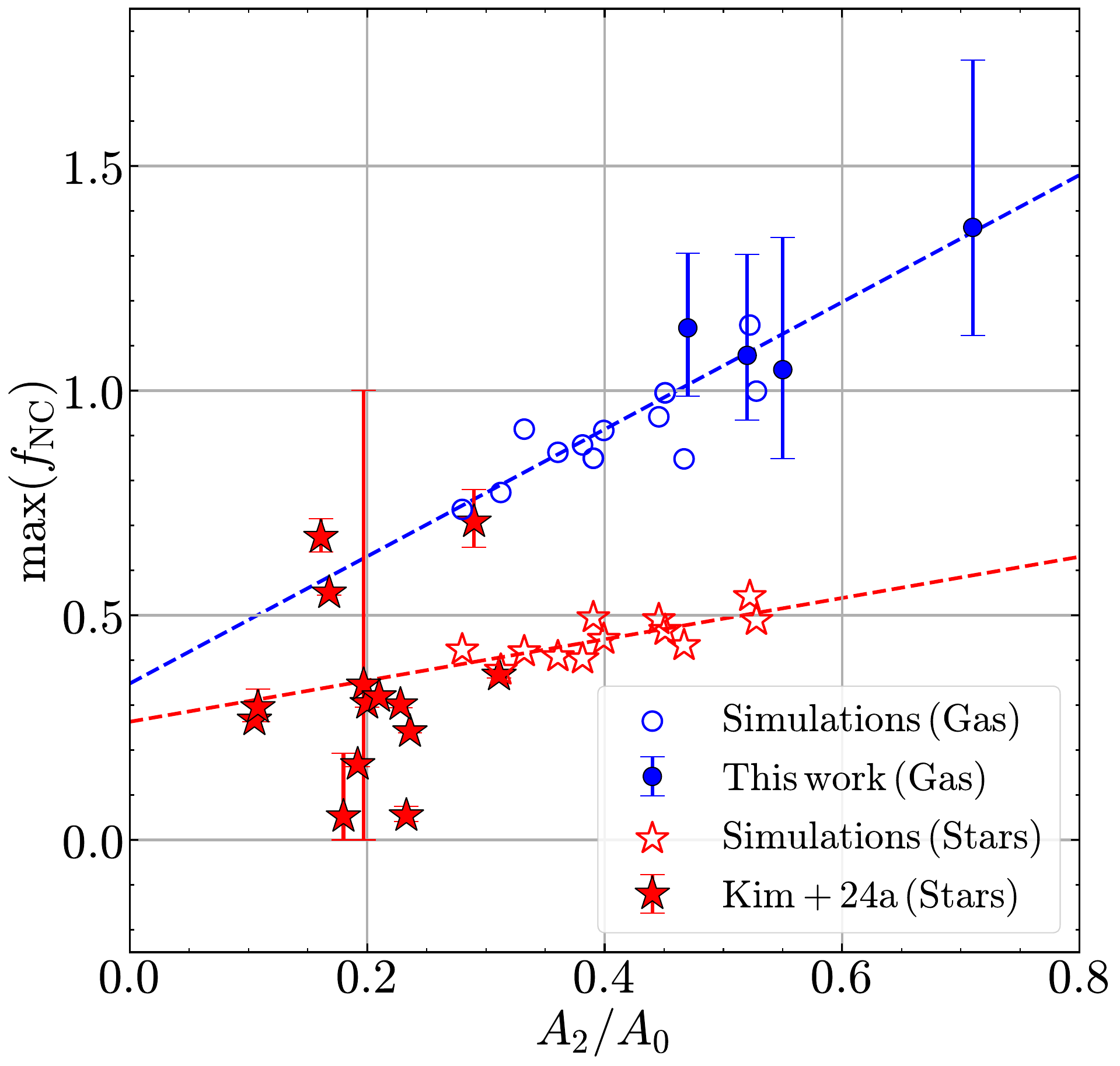}
\caption{
Maximum normalized amplitudes of noncircular motions, $\max(f_{\mathrm{NC}})$, over $0.2 \le R / R_b \le 0.8 $, as a function of bar strength, $A_2/A_0$, for gas (blue circles) and stars (red stars).
Open markers represent simulation measurements, while filled markers with error bars give the observational gas measurements from this work and the stellar measurements of \citet{Kim24a}.
The blue and red dashed lines show the best-fitting linear relations derived separately from the gas and stellar simulation measurements.
}
\label{fig:corr_comparison2}
\end{figure}

We quantitatively examine how the gaseous and stellar responses to bars differ. \cref{fig:corr_comparison2} compares their maximum normalized noncircular amplitudes as a function of bar strength. We include the gas measurements presented in \autoref{sec:correlation}, the corresponding stellar measurements from simulations, and the observational stellar results of \citet{Kim24a}. For the stellar component, the normalized noncircular amplitude is defined analogously using the parameters of the bisymmetric model (\autoref{eq:bisymmetric}) as
\begin{equation}
f_{\mathrm{NC}}(R)
=
\frac{\sqrt{V_{R,2}^{2}(R)+V_{T,2}^{2}(R)}}
     {V_{T,0}(R)}\,,
\label{eq:fNC_stars}
\end{equation}
which is the stellar counterpart of \cref{eq:fNC}. Both quantities measure the combined amplitude of noncircular motions relative to a characteristic rotation velocity.

The simulation measurements show that $\max(f_{\mathrm{NC}})$ increases with bar strength for both components, but the gas exhibits larger amplitudes and a steeper dependence on $A_2/A_0$. The best-fit linear relation for the stellar measurements is $\max (f_\text{NC})= 0.46 (A_2/A_0) + 0.26$, which lies systematically below the corresponding gas relation over the common range of bar strength. These results suggest that bars of comparable strength can produce substantially different normalized noncircular amplitudes in gas and stars.

While the PHANGS-MUSE gas measurements broadly follow the gas simulation relation, the stellar observations exhibit substantial scatter. \citet{Kim24a} found that stellar noncircular amplitudes correlate more strongly with bar ellipticity and the torque parameter than with $A_2 / A_0$.
They also discussed the possible effects of viewing geometry, measurement uncertainties, and boxy/peanut structures on the observed scatter. Intrinsic diversity in bar morphology and phase-space structure \citep[e.g.,][]{Skokos02,Patsis05,Debattista17} may also contribute, and would affect the stars more strongly than the dissipative gas, although its relative importance remains uncertain.

The systematic differences in normalized amplitudes can be understood in terms of the well-established dynamical differences between collisionless stars and dissipative gas. Although stars on elongated $x_1$-like orbits exhibit strong noncircular motions \citep{Baek25}, other orbital populations contribute weaker or differently phased motions \citep[e.g.,][]{Voglis07,Gajda16,Valluri16}, reducing the noncircular signature in the mean velocity field \citep[e.g.,][]{Abbott17}. Gas, by contrast, develops coherent, elongated streaming motions with sharp velocity transitions associated with bar-driven shocks \citep[e.g.,][]{Roberts79,Athanassoula92,Regan99}. Quantitative comparisons should also account for the larger intrinsic velocity dispersion of stars and the resulting asymmetric drift \citep[e.g.,][]{Gerssen97,Gerssen00,Dehnen98}, which lowers the mean stellar rotation used in the normalization.

\subsection{Impact of the Adopted Gas Tracer}
\label{sec:tracers}

CO line emission would be preferable for our analysis from a dynamical standpoint, as it traces the cold molecular gas and is generally less affected by feedback-driven localized motions than $\mathrm{H}\alpha$. In our sample, however, the CO emission is concentrated in molecular clouds, dust lanes, and nuclear regions, leaving parts of the bars sparsely sampled \citep[e.g.,][]{Sheth02,Leroy21a,Kim24b}. Such incomplete coverage weakens the constraints on the \ac{LOS} velocity model and may give disproportionate weight to the brightest CO-emitting regions. We therefore use the PHANGS--MUSE $\mathrm{H}\alpha$ velocity fields, which provide more complete spatial coverage across the bars.

The use of $\mathrm{H}\alpha$ can introduce several potential systematic effects. Ionized gas can exhibit local motions associated with expanding \ion{H}{2} regions, superbubbles, and supernova-remnant shocks \citep[e.g.,][]{Lopez11,Egorov23,Li24}. Random thermal and turbulent motions mainly broaden emission line, whereas pressure gradients can alter the mean gas velocity, and unresolved or asymmetric velocity components can shift the measured velocity centroid.
Furthermore, $\mathrm{H}\alpha$ emission can also arises from \ac{DIG}, which rotates more slowly than the star-forming gas \citep[e.g.,][]{Levy18,Levy19,denBrok20}.
These effects may bias the fitted velocity parameters in individual radial bins, particularly in central regions with high velocity dispersion.
A two-component fit to the emission-line profiles could help separate kinematically distinct \ac{DIG} emission and assess its impact on the measured velocities \citep[e.g.,][]{Boettcher17,denBrok20,Zhu24}. Because such a decomposition requires sufficient spectral resolution and signal-to-noise ratio, we leave it as a future test of the sensitivity of the recovered \textit{barflow} parameters to \ac{DIG} emission.

Nevertheless, several considerations suggest that the fitted velocity perturbations primarily trace bar-driven streaming motions. The model parameters are constrained by large-scale velocity variations across the bar (see \autoref{sec:los_fitting}), whereas feedback-driven motions are generally more localized. The reproduction of the S-shaped velocity pattern large-scale velocity residual structures is consistent with this interpretation. Simulations in which the cold and warm gas phases show similar large-scale bar-driven velocity patterns provide further support for the use of $\mathrm{H}\alpha$ \citepalias{Baek26}.
Moreover, if the reported rotational lags of diffuse ionized gas \citep[$\lesssim 10 \kms$;][]{denBrok20} also apply to our sample, their impact may be secondary to the strong bar-driven streaming motions inferred here. Tracer-dependent effects may therefore contribute only to localized residuals, parameter uncertainties, small offsets in the derived rotation curves, and some of the scatter in the noncircular amplitudes at fixed bar strength.

\section{Summary}\label{sec:summary}

We have applied the \textit{barflow} model \citepalias{Baek26} to spatially resolved PHANGS--MUSE $\mathrm{H}\alpha$ \ac{LOS} velocity fields of four barred galaxies (NGC 1512, NGC 3627, NGC 4303, and NGC 4535) to quantify bar-driven noncircular gas motions. When projected onto the sky plane, the model reproduces overall \ac{LOS} velocity pattern, including the characteristic S-shaped isovelocity contours observed across the bars. In the deprojected galactic plane, the inferred gas flows exhibit nonsinusoidal azimuthal velocity profiles, with the noncircular perturbation amplitudes reaching values comparable to the modeled mean rotation velocity, $V_{\rm rot}$, within the bars.

We find that the normalized amplitude of noncircular gas motions tends to increase with bar strength across our galaxy sample, broadly following the simulation-derived relation (\autoref{eq:corr_gas}).
The normalized noncircular amplitudes of gas are systematically larger than those of stars at comparable bar strengths. Our results support a connection between bar strength and the amplitude of noncircular gas motions \citep[see also][]{Kim24a,Baek25}. By combining the modeled $\mathrm{H}\alpha$ radial velocity fields with molecular gas surface-density distributions, we estimate the instantaneous net radial mass flux of molecular gas. The strongest net inward transport occurs in the inner bar regions, and the radially averaged net inflow rates within the bars are $\sim 0.2$--$3.3\Msun\,{\rm yr}^{-1}$ across the sample. These values represent estimates at the observed epoch under our kinematic model and should not be interpreted as time-averaged inflow rates.

\section*{Acknowledgments}
We are grateful to the anonymous referee for a careful reading and constructive comments that helped improve this paper.
This work was supported by the grant of the National Research Foundation of Korea (No.\ RS-2025-00517264).
T.K. acknowledges support from the Basic Science Research Program through the National Research Foundation of Korea (NRF) funded by the Ministry of Education (No.\ RS-2025-25399934).
D.J. acknowledges support from the National Research Foundation of Korea grant (No.\ RS-2025-00516904) funded by the Ministry of Science, ICT \& Future Planning.
S.K. acknowledges the computing time made available on the high-performance computer ``Lise'' at the NHR Center NHR@ZIB. This center is jointly supported by the Federal Ministry of Education and Research and the state governments participating in the NHR (www.nhr-verein.de).
Based on observations taken as part of the PHANGS-MUSE large program \citep{Emsellem22}. Based on data products created from observations collected at the European Organisation for Astronomical Research in the Southern Hemisphere under ESO programmes 1100.B-0651, 095.C-0473, and 094.C-0623 (PHANGS-MUSE; PI Schinnerer), as well as 094.B-0321 (MAGNUM; PI Marconi), 099.B-0242, 0100.B-0116, 098.B-0551 (MAD; PI Carollo) and 097.B-0640 (TIMER; PI Gadotti). This research has made use of the services of the ESO Science Archive Facility.
This paper makes use of the following ALMA data: ADS/JAO.ALMA\#2015.1.00925.S and ADS/JAO.ALMA\#2015.1.00956.S. ALMA is a partnership of ESO (representing its member states), NSF (USA) and NINS (Japan), together with NRC (Canada), NSTC and ASIAA (Taiwan), and KASI (Republic of Korea), in cooperation with the Republic of Chile. The Joint ALMA Observatory is operated by ESO, AUI/NRAO and NAOJ. The National Radio Astronomy Observatory is a facility of the National Science Foundation operated under cooperative agreement by Associated Universities, Inc.

\appendix
\section{SMUGGLE-Ring Galaxy Models}\label{sec:appendix_sim}

The simulation measurements used to derive the relation between bar strength and noncircular gas motions (\autoref{sec:correlation}) are taken from high-resolution simulations of isolated Milky Way-like disk galaxies \citet{Kwak26a,Kwak26b}.
The simulation sample consists of 12 snapshots from four galaxy models, with three snapshots at different times form each model. The models form a $2\times2$ grid in initial bulge mass and disk gas fraction, with bulge masses of $0$ and $2.5\times10^9\Msun$ and disk gas fractions of approximately $5$ and $10\%$. This parameter grid was chosen to produce bars with a range of strengths. For each snapshot, we measure the bar strength, $A_2/A_0$, and the maximum gas velocity amplitudes over the same normalized radial range adopted for the observations. These measurements give the linear relations shown in \cref{fig:corr_barflow}.

All four models share the same initial disk and dark matter halo structure, apart from differences in bulge mass and gas fraction. The initial collisionless configuration is generated with \texttt{GALIC} \citep{Yurin14}, after which a fraction of the stellar disk particles is converted into gas particles. The total disk mass is $6\times10^{10}\Msun$, with a radial scale length of $3\kpc$ and a vertical scale height of $0.3\kpc$. The stellar and gas masses vary according to the adopted gas fraction.

The dark matter halo follows a \citet{Hernquist90} profile with a total mass of $1.14\times10^{12}\Msun$ and a concentration parameter of $c=14$ which corresponds to a scale length of approximately $30\kpc$. When present, the stellar bulge also follows a Hernquist profile, with a mass of $2.5\times10^9\Msun$ and a scale length of $0.4\kpc$. The gas disk is initialized at $T=10^4\,\mathrm{K}$ with a metallicity of $0.3\,Z_\odot$. Each model is evolved in isolation for $5\Gyr$ without external gas accretion.

All models use baryonic and dark matter mass resolutions of $10^3\Msun$ and $10^4\Msun$, respectively, to minimize the gravitational shocks and numerical noise induced by massive dark matter particles \citep{Kwak25,Kwak26c}.
The gravitational softening lengths are $5\pc$ for stellar particles and $10\pc$ for dark matter particles, while gas cells use adaptive gravitational softening with a minimum value of $5\pc$.

The simulations are performed with the moving-mesh hydrodynamics code \texttt{AREPO} \citep{Springel10,Weinberger20} using the \texttt{SMUGGLE} (Stars and MUlti-phase Gas in GaLaxiEs) model for the multiphase \ac{ISM} and stellar feedback \citep{Marinacci19}. The model includes radiative cooling down to approximately $10\,\mathrm{K}$, cosmic-ray and photoelectric heating, star formation, and feedback from supernovae, stellar winds, photoionization, and radiation pressure.

\section{Time Variability of the Radial Mass Flux}\label{sec:appendix_mdot_time}

\begin{figure}[t]
\plotone{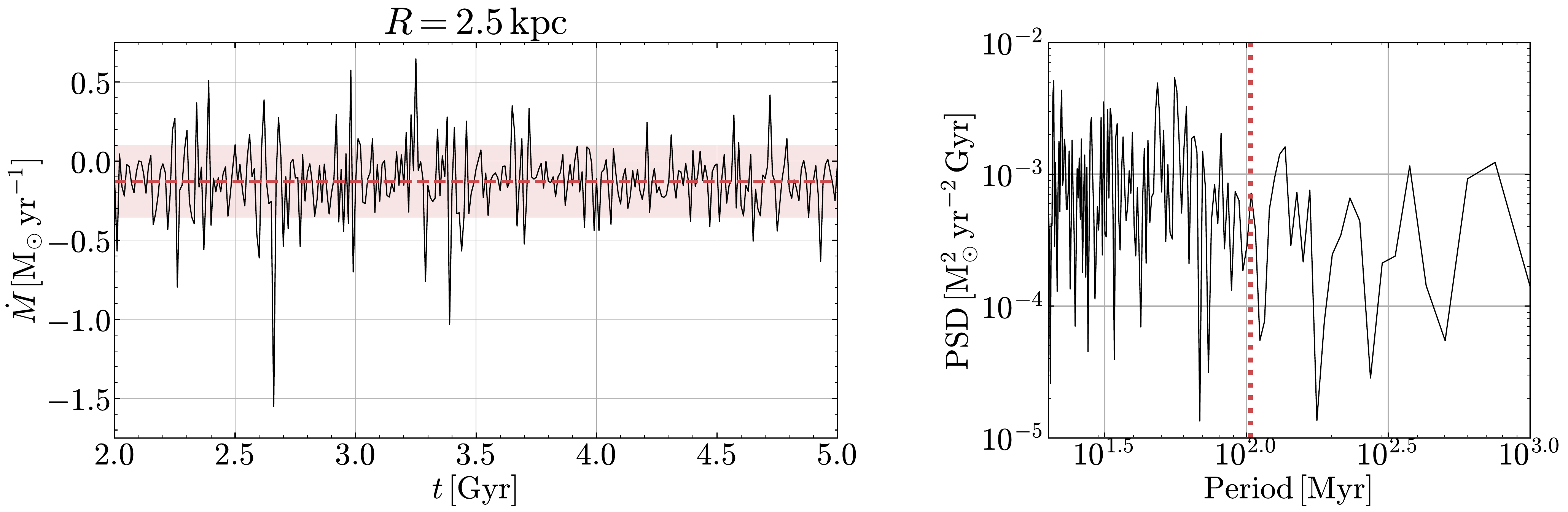}
\caption{
Left: temporal evolution of the instantaneous radial mass flux $\dot{M}$ of gas with $T < 10^{4.5}\,\mathrm{K}$ at a fixed radius $R = 2.5\kpc \simeq 0.5R_b$ over $t = 2$--$5\Gyr$ in the SMUGGLE-Ring model with no bulge and an initial disk gas fraction of $\sim10\%$, sampled at intervals of $\Delta t = 10\Myr$. The horizontal dashed line and the shaded band indicate the temporal mean $\langle \dot{M} \rangle_t$ and the $\pm1\sigma_{\dot{M}}$ range, respectively. Right: corresponding Fourier power spectral density as a function of period. The vertical dotted line marks the local orbital period $t_{\rm orb}$ at $R = 2.5\kpc$.
}
\label{fig:Mdot_time}
\end{figure}

The net radial mass flux in \cref{eq:mdot} sums the inward and outward contributions over the full azimuthal range at a single epoch, without averaging over time. To examine its temporal variability, we use the SMUGGLE-Ring model described in \autoref{sec:appendix_sim} with no bulge and an initial disk gas fraction of $\sim 10\%$.

The left panel of \cref{fig:Mdot_time} shows the instantaneous radial mass flux $\dot{M}$ of cold and warm gas ($T < 10^{4.5}\,\mathrm{K}$) at a fixed radius of $R=2.5\kpc$, approximately half the bar length, over $t = 2$--$5\Gyr$. The mass flux fluctuates substantially, with a temporal mean of $\langle \dot{M} \rangle_{t} = -0.129 \Msun\,\mathrm{yr}^{-1}$ and a temporal standard deviation of $\sigma_{\dot{M}} = 0.226 \Msun\,\mathrm{yr}^{-1}$, nearly twice the magnitude of the mean. The instantaneous flux repeatedly changes sign, indicating episodes of net outward transport despite the negative time mean \citep[e.g.,][]{Armillotta19,Tress20}.

The right panel shows the corresponding Fourier power spectral density. The largest peak occurs at a period of $53.75 \Myr = 0.52\,t_{\mathrm{orb}}$, where $t_\mathrm{orb}$ is the local orbital period at $R=2.5\kpc$. Power is, however, distributed over a broad range of periods, indicating that variations on multiple timescales contribute to $\dot{M}$. This may reflect several physical processes operating on different timescales \citep[e.g.,][]{Sormani18}, although the power spectrum alone does not identify the underlying mechanisms.

These results indicate that a single-epoch estimate of the net radial mass flux, such as those presented in \autoref{sec:molecular_flow}, can differ from the time-averaged value by more than the magnitude of that value, and even in sign.

\bibliography{biblist}{}
\bibliographystyle{aasjournal}


\end{document}